%% file: main.tex
\documentclass[%
 aip,
 amsmath,amssymb,
 preprint,%
]{revtex4-1}

\usepackage{array}[=2016-10-06]
\usepackage{graphicx}
\usepackage{subcaption}
\usepackage{dcolumn}
\usepackage{bm}

\usepackage[utf8]{inputenc}
\usepackage[T1]{fontenc}
\usepackage{mathptmx}
\usepackage{etoolbox}
\makeatletter
\def\@email#1#2{%
 \endgroup
 \patchcmd{\titleblock@produce}
  {\frontmatter@RRAPformat}
  {\frontmatter@RRAPformat{\produce@RRAP{*#1\href{mailto:#2}{#2}}}\frontmatter@RRAPformat}
  {}{}
}%
\makeatother
\begin{document}


\title[Electrostatic adsorption and excluded volume in osmolyte-modulated disjoining pressure]{Electrostatic Adsorption and Excluded Volume in Osmolyte-Modulated Disjoining Pressure of Nanoconfined Electrolytes}

\author{Alexey Semenchuk}
\affiliation{Laboratory of Computational Physics, HSE University, Tallinskaya St. 34, 123458 Moscow, Russia}

\author{Victoria Vasileva}
\affiliation{Laboratory of Computational Physics, HSE University, Tallinskaya St. 34, 123458 Moscow, Russia}
\affiliation{Frumkin Institute of Physical Chemistry and Electrochemistry, Russian Academy of Sciences, 31-4 Leninsky Prospect, 119071 Moscow, Russia}

\author{Nikolai Kalikin}
\affiliation{Laboratory of Computational Physics, HSE University, Tallinskaya St. 34, 123458 Moscow, Russia}
\affiliation{Laboratory of Multiscale Modeling of Molecular Systems, G.~A. Krestov Institute of Solution Chemistry of the Russian Academy of Sciences, Akademicheskaya St. 1, 153045 Ivanovo, Russia}

\author{Petr E. Brandyshev}
\affiliation{Laboratory of Computational Physics, HSE University, Tallinskaya St. 34, 123458 Moscow, Russia}
\affiliation{School of Applied Mathematics, HSE University, Tallinskaya St. 34, 123458 Moscow, Russia}

\author{Yury A. Budkov}
\email{ybudkov@hse.ru}
\affiliation{Laboratory of Multiscale Modeling of Molecular Systems, G.~A. Krestov Institute of Solution Chemistry of the Russian Academy of Sciences, Akademicheskaya St. 1, 153045 Ivanovo, Russia}
\affiliation{Laboratory of Computational Physics, HSE University, Tallinskaya St. 34, 123458 Moscow, Russia}
\affiliation{School of Applied Mathematics, HSE University, Tallinskaya St. 34, 123458 Moscow, Russia}

\author{Ilia Kopanichuk}
\affiliation{Moscow Institute of Physics and Technology, Dolgoprudny, Russia}

\date{\today}

\begin{abstract}
We investigate the effect of zwitterionic osmolytes on the disjoining pressure of an aqueous electrolyte confined between charged walls. Grand canonical Monte Carlo simulations are performed for the primitive model of this electrolyte, the same model as in the modified Poisson--Boltzmann theory of Vasileva \textit{et al.} The simulations include explicit wall charges, the excluded volume of particles and electrostatic correlations. The osmolytes are represented by rigid dipolar hard spheres with the parameters of the glycine and glycylglycine models. The normal pressure is evaluated using the method of planes, including the Coulomb and hard-sphere contributions. At a pore width of 3~nm, a nominal surface charge density of $-20$~$\mu$C/cm$^2$ and a nominal reservoir osmolyte concentration of 1~M, the disjoining pressure increases by approximately 26\% for glycine and by approximately 54\% for glycylglycine relative to the osmolyte-free electrolyte. Uncharged particles of the same size instead reduce the pressure. The charged osmolytes are enriched in the near-wall layer. However, their total population in the pore is lower than in an equal volume of the reservoir. The pressure increase is associated with electrostatic adsorption and a larger hard-sphere contribution from osmolyte--counterion pairs. The Maxwell relation between the disjoining pressure and the surface excess shows why pore depletion does not determine the sign of the pressure change. The relevant quantity is the derivative of the surface excess with respect to pore width. The simulations support this relation over most of the investigated concentration range. A discrepancy remains for glycylglycine at the highest concentration.
\end{abstract}

\maketitle

\input{sections/introduction}
\input{sections/methods}
\input{sections/results}
\input{sections/conclusion}

\section*{Supplementary Material}
See the supplementary material for the details of the model, the grand canonical simulation, the Coulomb interaction and the validation of the code, the routes to the disjoining pressure and its contributions, the surface excess of zwitterions and the check of the Maxwell relation, and the list of simulated state points.

\section*{Data Availability Statement}
The data that support the findings of this study are available within the article and its supplementary material. The Monte Carlo simulation code that produced these data is openly available at \url{https://github.com/FlufffyMelon/osmolytes-gcmc}.

\begin{acknowledgments}
NK, VV and AS thank the Russian Science Foundation (Grant No.~26-71-00117) for financial support. Numerical calculations were made at CCP, computational resources of Center for Computational Physics at MIPT.
\end{acknowledgments}

\renewcommand{\bibsection}{\section*{References}}

\bibliography{main}

\end{document}

%% file: sections/introduction.tex
\section*{Introduction}

Electrolytes confined in nanopores occur in electrochemical energy storage devices. An example is supercapacitors, whose carbon electrodes store ions in nanopores~\cite{simon2008materials, fedorov2014ionic, kondrat2023theory}. The solution in such pores exerts a pressure on the pore walls, which deforms the electrodes during charging and discharging~\cite{koczwara2017insitu, gor2017adsorption, kolesnikov2022models, kolesnikov2025electrosorption}. Repeated deformation reduces the lifetime of the electrodes, and a strong attraction between the walls may even cause the pores to collapse~\cite{vasileva2025osmolyte}. The mechanical force between the pore walls is conveniently characterized by the disjoining pressure.

The concept of the disjoining pressure was introduced by Derjaguin as the difference between the normal pressure in a thin film and the pressure of the bulk phase in equilibrium with it~\cite{derjaguin1936anomalien, derjaguin1987surface}. For charged surfaces in an electrolyte, its electrostatic part is described by the DLVO theory~\cite{derjaguin1941theory, verwey1948theory}, which is based on the Poisson--Boltzmann picture of the double layer~\cite{gouy1910constitution, chapman1913contribution, stern1924theorie}. For a slit pore containing only counterions, Langmuir showed that the disjoining pressure is equal to the ideal osmotic pressure of the ions at the midplane~\cite{langmuir1938role}. In nanopores, however, the assumptions of the Poisson--Boltzmann theory often break down. The theory treats ions as point charges and therefore overestimates their concentration near highly charged walls~\cite{bikerman1942structure, borukhov1997steric, kilic2007steric, kornyshev2007double}. It neglects the correlations between ions, which may even turn the repulsion between like-charged surfaces into attraction~\cite{guldbrand1984electrical, kjellander1984correlation, moreira2001binding, netz2001electrostatistics, levin2002electrostatic, naji2013perspective}. Finally, the solvent is described only by its dielectric constant, although its polar molecules respond to the strong field near the walls~\cite{abrashkin2007dipolar}. Budkov and co-workers developed a series of modified Poisson--Boltzmann theories that include these effects, together with a consistent way to calculate the stress tensor and the disjoining pressure~\cite{budkov2018theory, budkov2022modified, budkov2024thermomechanical, mazur2024understanding}. Monte Carlo simulation of the primitive model remains the main tool for testing such theories~\cite{torrie1980electrical, valleau1980primitive, boda1998monte}, including the calculation of forces between charged walls~\cite{guldbrand1984electrical, valleau1991colloid}.

The effect of electrically neutral but polar solutes on the force between charged surfaces is less well established. Examples include zwitterionic osmolytes such as glycine and betaine. They carry two opposite charges and have a large dipole moment~\cite{vasileva2025osmolyte}. Govrin et al. showed experimentally that these molecules restore the electrostatic repulsion between charged surfaces that was screened by salt~\cite{govrin2018zwitterionic}. In contrast, Ridwan et al. found that glycine accumulates at charged interfaces but does not change their surface potential and the forces between them~\cite{ridwan2022zwitterions}. Recently, Vasileva et al. proposed a modified Poisson--Boltzmann theory of an electrolyte with zwitterions in a charged slit pore~\cite{vasileva2025osmolyte}. The theory predicts an increase in both the differential capacitance and the disjoining pressure upon addition of zwitterions. According to the theory, the field of the walls draws zwitterions into the pore and increases the local dielectric permittivity, which weakens the screening of the walls and raises the osmotic pressure in the pore.

The modified Poisson--Boltzmann theory neglects correlations between ions and dipoles and treats the excluded volume in a local approximation~\cite{vasileva2025osmolyte}. Both limitations may be important in a narrow pore, where counterions and zwitterions compete for the available space. The steric exclusion of zwitterions from the gap between the walls creates the depletion attraction between them, since the osmotic pressure of zwitterions outside the gap is not balanced inside~\cite{asakura1954interaction}, while the field of the walls attracts the zwitterions to the charged surfaces. The interplay between these effects determines the structure of the confined solution and the resulting disjoining pressure.

Here we examine these predictions using grand canonical Monte Carlo simulations of a corresponding primitive model with discrete wall charges, hard-core interactions and electrostatic correlations. The grand canonical ensemble keeps the pore in equilibrium with a reservoir of a given composition, which is necessary for a correct calculation of the disjoining pressure~\cite{kopanichuk2017disjoining, frenkel2023understanding}. To assess the role of electrostatic interactions, we compare zwitterions with their uncharged analogues of the same size. We calculate concentration and orientational profiles, the disjoining pressure and its mechanical decomposition. Finally, we use a Maxwell relation that connects the disjoining pressure with the surface excess of zwitterions. This relation permits a thermodynamic interpretation of the pressure increase. The interpretation holds even when the pore-averaged osmolyte concentration is below its reservoir value.

%% file: sections/methods.tex
\section*{Methods}

\begin{figure*}[t]
  \centering
  \begin{minipage}[b]{0.4480\textwidth}
    \raggedright\textbf{(a)}\\[2pt]
    \includegraphics[width=\linewidth]{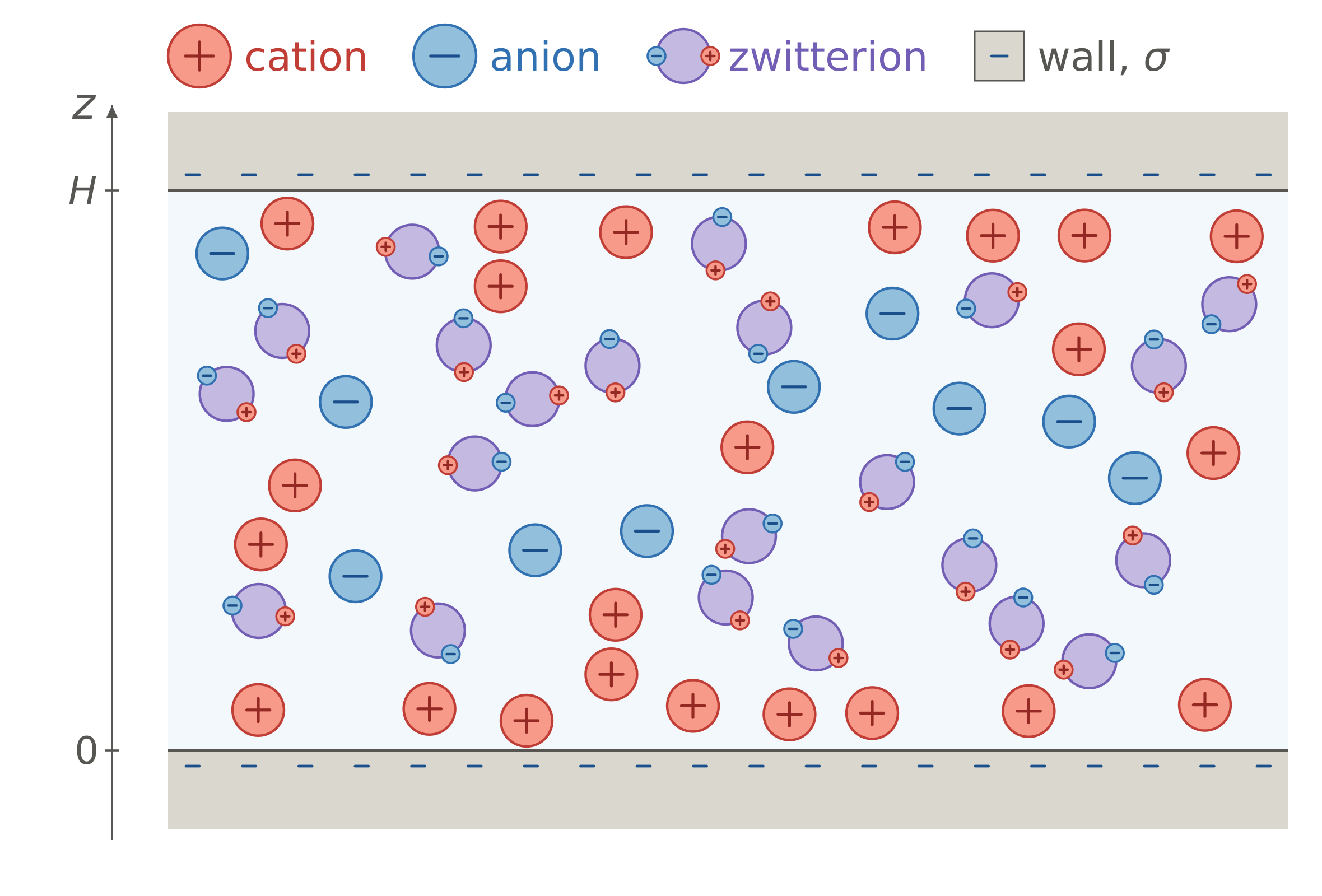}
  \end{minipage}\hfill
  \begin{minipage}[b]{0.5201\textwidth}
    \raggedright\textbf{(b)}\\[2pt]
    \includegraphics[width=\linewidth]{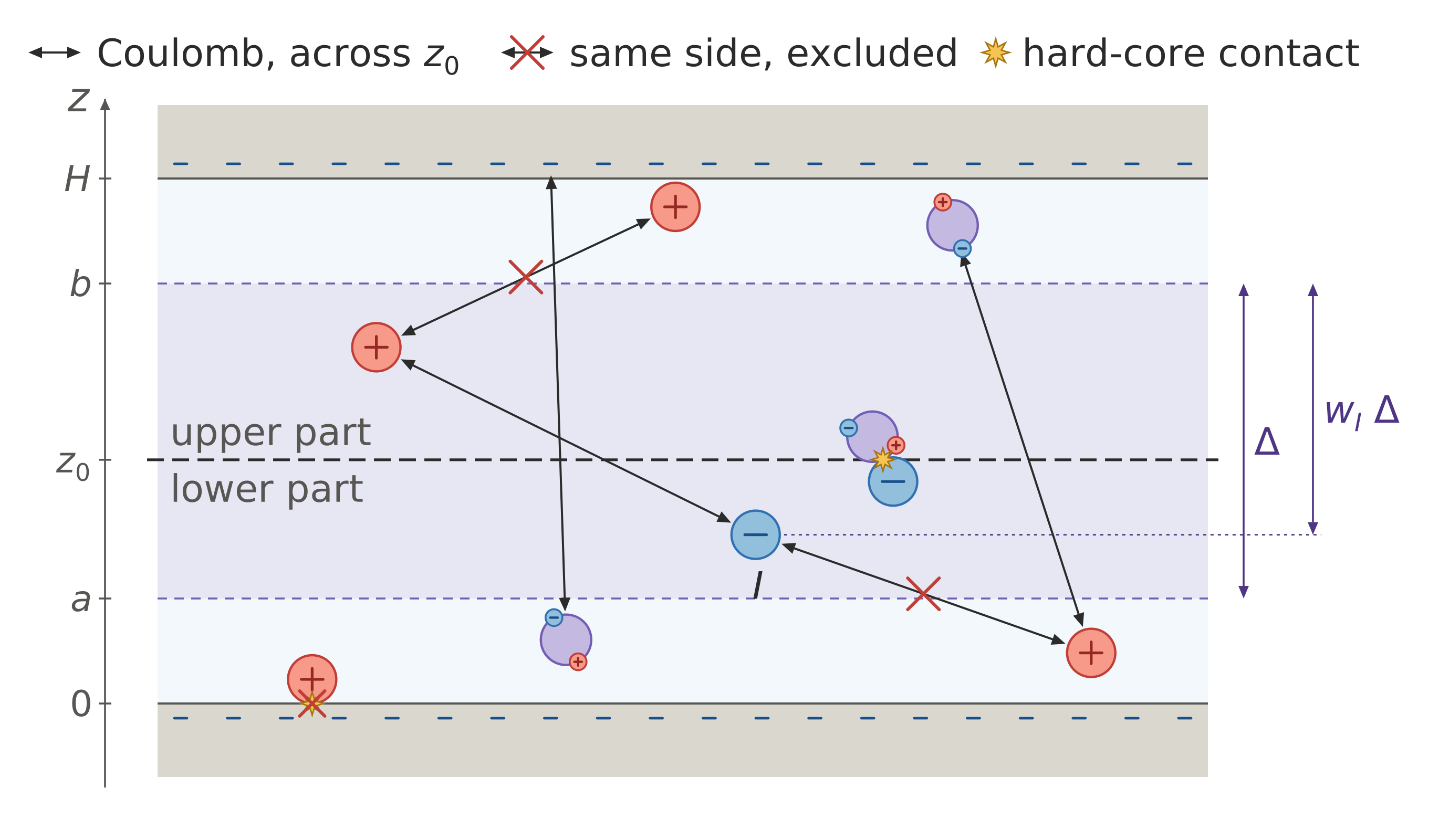}
  \end{minipage}
  \caption{(a) Scheme of the simulated system. Cations, anions and zwitterions in implicit water are confined in a slit pore of width $H$ between two walls carrying explicit point charges with the surface charge density $\sigma$. A zwitterion is a rigid hard sphere with two opposite point charges at its poles. (b) Scheme of the calculation of the normal pressure by the method of planes (not to scale). The bodies of the system (ions, zwitterions and walls) are assigned to the lower or the upper part according to the position of their centres relative to the plane $z_0$. Only the interactions across the plane contribute to the pressure. The Coulomb interactions between bodies on different sides of the plane are shown by arrows, and the interactions between bodies on the same side (crossed out) do not contribute. The star marks a contact of hard cores. A contact across the plane contributes to the hard-sphere term $P_{hs}$, while a contact of a particle with the wall (crossed out) does not contribute. The pressure is averaged over the planes of the central band $[a, b]$ of width $\Delta$, and $w_I$ is the fraction of the planes of the band located above the centre of the body $I$.}
  \label{fig:model}
\end{figure*}

\subsection*{Model}

The simulated system is a rectangular cell $L \times L \times H$ with $L$~=~20~nm and periodic boundary conditions along the $x$ and $y$ axes (Fig.~\ref{fig:model}a). The pore width $H$ was varied from 3 to 11~nm. The solution is described by the primitive model, in which water is a continuous dielectric with the permittivity $\epsilon_w$~=~78, while the ions and the zwitterions are treated explicitly. The ions are represented by hard spheres with the effective hydrated radii $r_+$~=~0.331~nm and $r_-$~=~0.383~nm~\cite{mazur2024understanding, nightingale1959phenomenological} and the charge $\pm 1e$. As in the theory~\cite{vasileva2025osmolyte}, a zwitterion is a rigid hard sphere with the charges $+1e$ and $-1e$ at its poles. The diameter of the sphere $d_z$ is equal to the distance between the charges and is set by the dipole moment $p_z = e d_z$. We consider zwitterions with the parameters of glycine (Gly), with $p_z$~=~17~D and $d_z$~=~0.354~nm, and of glycylglycine (GlyGly), with $p_z$~=~27.6~D and $d_z$~=~0.575~nm~\cite{pethig1984dielectric}. Both solutes are represented by coarse-grained zwitterionic spheres. The model does not resolve their atomistic structure. All simulations were performed at $T$~=~298~K.

The walls carry explicit point charges $-1e$ at the nodes of a square lattice, rather than the effective potential of a charged plane~\cite{yi2017note}. This representation accounts for the microscopic heterogeneity of the surface charge and for the local electrostatic interactions between the charges of the walls and the particles. Since the number of charges on a wall must be a square of an integer, the actual surface charge densities differ from the nominal values $\sigma$~=~$-5$, $-10$, $-15$ and $-20$~$\mu$C/cm$^2$ by less than 4\% ({Table~S1}). Since the walls are negatively charged, the counterions are cations. Their number exceeds the number of anions by the total number of charges of the walls, so the system as a whole is electrically neutral. The particles interact through the Coulomb potential and the hard-sphere potential, and the walls are hard {(Sec.~S1)}. The charges of zwitterions have small hard cores with the radius 0.1~nm, which only prevent them from coinciding with other charges of zwitterions or of the walls.

To assess the role of electrostatic interactions in the presence of the excluded volume, we also simulated their uncharged analogues, denoted by $q$~=~0. In these molecules, the charges at the poles are set to zero, while the hard sphere and the hard cores of the charges are kept. Both diameters $d_z$ were considered, so the uncharged analogues have the same size as glycine and glycylglycine.

\subsection*{Grand canonical simulation}

The pore was simulated by the Monte Carlo method in the grand canonical ($\mu VT$) ensemble~\cite{norman1969investigations, adams1974chemical, frenkel2023understanding}, in which the pore is in equilibrium with a reservoir of a given composition. The volume, the temperature, the chemical potential of zwitterions $\mu_z$ and the chemical potential of salt $\mu_s = \mu_+ + \mu_-$ are fixed, while the numbers of particles in the pore fluctuate. At each step, one trial move is chosen at random. With probability 0.6, a random ion or zwitterion is displaced, and a zwitterion is also rotated around the centre of its hard sphere. With probability 0.1 each, a zwitterion is inserted or removed, and with the same probability a pair of a cation and an anion is inserted or removed. Ions are inserted and removed only in pairs~\cite{valleau1980primitive}, so the system stays electrically neutral. The moves are accepted with the standard probabilities of the grand canonical ensemble~\cite{frenkel2023understanding} {(Sec.~S2.1)}.

The chemical potentials are measured relative to an isolated molecule, {$\mu_i = kT \ln(N_A C_i \Lambda_i^3) + \mu_i^{ex}$, where $C_i$} is the concentration of the species $i$ in the reservoir, $\Lambda_i$ is its thermal wavelength, $N_A$ is the Avogadro constant and $\mu_i^{ex}$ is the excess chemical potential. To start close to equilibrium, $\mu_i^{ex}$ were estimated from the equation of state of the solution~\cite{mansoori1971equilibrium, boublik1970hard, debye1923theorie} ({Sec.~S2.2}). This estimate is approximate, so the concentrations in the reservoir at these chemical potentials were obtained from a separate grand canonical simulation of the reservoir. They differ from the target values by less than 1.6\% for zwitterions and by less than 10\% for salt. The pore and the reservoir were simulated at the same chemical potentials. Therefore, each state point is defined by the concentrations obtained in the simulation of the reservoir. The target concentrations are only nominal.

The Coulomb interaction was calculated by the Ewald3D method~\cite{allen2017computer} with the correction for the total dipole moment along the $z$ axis~\cite{yeh1999ewald, ballenegger2009simulations} and a vacuum gap of at least 25~nm between the periodic images of the pore {(Sec.~S2.3)}. With a wide vacuum gap and this correction, the method approximates the Ewald2D method at a much lower cost~\cite{fedorov2014ionic, arnold2002electrostatics}. {The parameters were chosen by the error estimates of Kolafa and Perram~\cite{kolafa1992cutoff} for a relative accuracy of $10^{-6}$}, and the error of the energy change in a move does not exceed $10^{-4}\,kT$. The simulations were performed with an in-house Python code with GPU support (CuPy~\cite{nishino2017cupy}). {The grand canonical moves were tested on the ideal gas and the hard-sphere mixture, and the Ewald sums were tested on the NaCl crystal (Sec.~S2.4).} The first 15\% of the steps of each run were discarded. All errors in this work are one standard error. The statistical errors were estimated by block averaging~\cite{flyvbjerg1989error}, and the error of the disjoining pressure combines the errors of $P_{zz}$ and $P_b$. Two estimates are considered statistically consistent when their difference is smaller than twice the estimated combined uncertainty.

\subsection*{Concentration profiles and orientation}

{The concentration profile of the species $i$ (cations, anions or zwitterions) is $c_i(z) = \langle N_i(z) \rangle / (N_A A \Delta z)$. Here $N_i(z)$ is the number of centres of particles of this species in the layer of thickness $\Delta z$ centred at the coordinate $z$, and $A = L^2$ is the area of the wall. The layer thickness is 0.02~nm for ions and 0.05~nm for zwitterions. The position of a zwitterion is the centre of its hard sphere. The profiles were symmetrized with respect to the midplane of the pore.} The orientation of a zwitterion is described by the angle $\theta$ between its dipole moment and the normal to the nearest wall directed into the pore. The dipole moment points from the negative charge to the positive charge, so $\cos\theta = -1$ means that the positive charge is turned to the wall, and $\cos\theta = 1$ means that the negative charge is turned to the wall. The mean value $\langle \cos\theta \rangle$ at a distance $z$ from the wall is averaged over the zwitterions whose centres lie in the layer at this distance. For randomly oriented zwitterions, $\langle \cos\theta \rangle = 0$.

\subsection*{Disjoining pressure}

The disjoining pressure was introduced by Derjaguin as the difference between the normal pressure exerted by a thin film on its boundaries and the pressure of the bulk phase with which the film is in equilibrium~\cite{derjaguin1936anomalien, derjaguin1987surface}. For a slit pore,
\begin{equation} \label{eq:disjoining}
    \Pi = P_{zz} - P_b,
\end{equation}
where $P_{zz}$ is the normal pressure in the pore and $P_b$ is the pressure of the reservoir at the same chemical potentials $\mu_s$ and $\mu_z$~\cite{kopanichuk2017disjoining}. In a planar pore, mechanical equilibrium requires that $P_{zz}$ does not depend on $z$~\cite{todd1995pressure, varnik2000molecular}.

The pressure of the reservoir was obtained from the simulation of the reservoir in a cubic periodic cell with the side 10.6~nm. It is the sum of the ideal, the hard-sphere and the electrostatic contributions,
\begin{equation} \label{eq:pbulk}
    P_b = \frac{N_{mol} kT}{V} + P_{hs} + P_{el},
\end{equation}
where $N_{mol}$ is the number of molecules (ions and zwitterions) in the cell and $V$ is its volume. The hard-sphere contribution was calculated by the volume perturbation method~\cite{eppenga1984monte, harismiadis1996efficient, demiguel2006nature}, and the electrostatic contribution was calculated from the molecular virial of the Coulomb forces~\cite{ciccotti1986molecular, nose1983constant, alejandre1995molecular} ({Sec.~S3.1}).

Several routes to the normal pressure in the pore are used in the literature. In the Poisson--Boltzmann theory, the electric field vanishes at the midplane, and $P_{zz}$ is equal to the osmotic pressure of ions at this plane~\cite{langmuir1938role}. In a simulation, this route requires a local equation of state, which is not known for a fluid with strong correlations and excluded volume {(Sec.~S3.2)}. The contact theorem relates $P_{zz}$ to the concentration of particles at the wall and to the electrostatic force on the wall~\cite{henderson1978some, henderson1979exact, carnie1981statistical, wennerstrom1982cell}. At $\sigma$~=~$-20$~$\mu$C/cm$^2$, however, these two terms are close to 30~MPa each, while their difference is about 2~MPa, and the concentration at the wall has to be extrapolated from a steep profile {(Sec.~S3.3)}. The thermodynamic route gives $\Pi$ as the derivative of the grand potential with respect to the pore width~\cite{derjaguin1987surface} and requires a series of simulations at different widths {(Sec.~S3.4)}.

In this work, we use the method of planes, which avoids these problems. It does not require a local equation of state, and since $P_{zz}$ does not depend on $z$, it can be averaged over many planes. Our tests show that it gives the same $\Pi$ as the contact theorem with a statistical error 4 to 40 times smaller {(Fig.~S1)}. In addition, the method of planes divides $P_{zz}$ into the ideal, the electrostatic and the hard-sphere contributions, which we use below to discuss the mechanism.

In the method of planes, the normal pressure is calculated from the total force between the parts of the system on the two sides of a plane~\cite{irving1950statistical, harasima1958molecular, todd1995pressure, shi2023perspective}. Kopanichuk et al. used this approach to calculate the disjoining pressure in grand canonical Monte Carlo simulations of a fluid in slit pores~\cite{kopanichuk2017disjoining, kopanichuk2015edge}, and in this work we extend it to the long-range Coulomb interaction and to hard cores. A plane $z = z_0$ parallel to the walls divides the system into two parts. Each body, namely an ion, a zwitterion as a whole or a wall with its charges, belongs to the part where its centre $Z_I$ lies. The centre of a zwitterion is the centre of its hard sphere. The normal pressure at the plane is then
\begin{equation} \label{eq:mop}
    P_{zz}(z_0) = kT n(z_0) - \frac{1}{A} \sum_{Z_I < z_0} F^{>}_{z,I},
\end{equation}
where $n(z_0)$ is the number density of the centres of molecules at the plane and $F^{>}_{z,I}$ is the $z$ component of the force on the body $I$ from all bodies above the plane. The first term is the ideal term, and the second term is the contribution of the interactions across the plane (Fig.~\ref{fig:model}b). Since each molecule belongs entirely to one side, the intramolecular forces cancel out by Newton's third law. The molecules are rigid, so the ideal term contains only their centres. The force $F^{>}_{z,I}$ includes the Coulomb forces and the impulsive forces of the hard cores, and the latter are treated below as the hard-sphere contribution $P_{hs}$.

At a single plane, $P_{zz}(z_0)$ is noisy, since its ideal term depends on the number of molecules in a thin layer. Since $P_{zz}$ does not depend on $z_0$, we average it over all planes of the central band $a \le z_0 \le b$ with $a$~=~0.6~nm and $b = H - 0.6$~nm. This average is equivalent to the volume-averaged pressure tensor of the band~\cite{heyes2011equivalence, smith2012control, lion2012computing}. By Newton's third law, the averaged contribution of the interactions can be written through the total force on each body multiplied by its weight $w_I$,
\begin{equation} \label{eq:mop_band}
    P_{zz} = \frac{kT \langle N_{band} \rangle}{A\Delta} - \frac{1}{A} \left\langle \sum_{I} w_I F_{z,I} \right\rangle + P_{hs},
\end{equation}
\begin{equation} \label{eq:weights}
    w_I = \min\left[\max\left(\frac{b - Z_I}{\Delta}, 0\right), 1\right],
\end{equation}
where $\Delta = b - a$, $N_{band}$ is the number of centres of molecules in the band, $F_{z,I}$ is the $z$ component of the total Coulomb force on the body $I$, and $w_I$ is the fraction of the planes of the band that lie above the centre of the body. The lower wall and all bodies below the band have $w_I = 1$, and the upper wall and all bodies above the band have $w_I = 0$. Only the total Coulomb forces from the Ewald method are required, so the long-range interaction is taken into account without a cutoff.

The hard-sphere contribution $P_{hs}$ was calculated by a virtual displacement of the bodies, similarly to the reservoir. This is a local variant of the volume perturbation method, in which only the central band is compressed along the $z$ axis~\cite{gloor2005test, demiguel2006detailed, brumby2011subtleties}. Each body is shifted along $z$ by $\delta w_I$, which corresponds to a uniform compression of the band by $\delta$, and
\begin{equation} \label{eq:phs_slit}
    P_{hs} = \frac{kT}{A} \lim_{\delta \to 0} \frac{\langle N_{ov}(\delta) \rangle}{\delta},
\end{equation}
where $N_{ov}(\delta)$ is the number of pairs of particles of different bodies that overlap after this shift. The limit was obtained by the Richardson extrapolation from $\delta$~=~0.02 and 0.04~nm. {Other extrapolations change $\Pi$ by less than 0.02~MPa on average and by at most 0.11~MPa (Sec.~S3.5).} The boundaries of the band were chosen so that every body that can touch a wall lies outside the band. Such bodies have the same weight as their wall, so the collisions with the walls do not contribute to $P_{zz}$.

The three terms of eq.~\eqref{eq:mop_band} are the ideal, the electrostatic and the hard-sphere contributions to $P_{zz}$, and eq.~\eqref{eq:pbulk} contains the same three contributions to $P_b$. The difference between the corresponding terms gives the contribution to $\Pi$, and the sum of these differences is equal to $\Pi$. The ideal contribution can be divided between the species, and the hard-sphere contribution can be divided between the types of overlapping pairs, for example the pairs of a zwitterion and a counterion. Unlike their sum, the individual contributions depend on the position of the plane. In this work, all of them are averaged over the same central band.

\subsection*{Surface excess and the Maxwell relation}

The disjoining pressure can also be defined thermodynamically~\cite{derjaguin1987surface}. Let $\Omega$ be the grand potential of the pore and $\Omega_b = -P_b A H$ the grand potential of the same volume of the reservoir. At a fixed temperature, wall area and surface charge density, the excess grand potential per unit area $\omega = (\Omega - \Omega_b)/A$ changes as
\begin{equation} \label{eq:domega}
    d\omega = -\Pi\, dH - \Gamma_z\, d\mu_z - \Gamma_s\, d\mu_s,
\end{equation}
\begin{equation} \label{eq:excess}
    \Gamma_z = \frac{\langle N_z \rangle}{A} - \rho_z^b H, \qquad
    \Gamma_s = \frac{\langle N_- \rangle}{A} - \rho_s^b H,
\end{equation}
where $\Gamma_z$ and $\Gamma_s$ are the surface excesses of zwitterions and salt, and $\rho_z^b$ and $\rho_s^b$ are their number densities in the reservoir. The surface excess of salt is defined through the number of anions, since the number of cations exceeds it by the fixed number of charges of the walls. $\Gamma_z$ is the number of zwitterions per unit area that the pore contains in addition to the same volume of the reservoir, and $\Gamma_z < 0$ means that the pore is depleted of zwitterions.

Since $\omega$ is a function of state, its mixed second derivatives are equal, which gives the Maxwell relation
\begin{equation} \label{eq:maxwell}
    \left(\frac{\partial \Pi}{\partial \mu_z}\right)_{H, \mu_s, \sigma} = \left(\frac{\partial \Gamma_z}{\partial H}\right)_{\mu_z, \mu_s, \sigma}.
\end{equation}
This relation follows only from the existence of the grand potential and therefore holds for any model of the solution. It shows that the sign of the effect of zwitterions on $\Pi$ is set not by the sign of $\Gamma_z$ but by its dependence on the pore width. It also connects two quantities that we obtain by completely different routes. The disjoining pressure is calculated mechanically by the method of planes, while the surface excess is obtained by counting the zwitterions in the pore.

We check eq.~\eqref{eq:maxwell} in the integral form. At a fixed pore width, its integration along the series of $C_z$ gives
\begin{equation} \label{eq:maxwell_int}
    \Delta\Pi(C_z) = \int_0^{C_z} \left(\frac{\partial \Gamma_z}{\partial H}\right) d\mu_z + \int_0^{C_z} \left(\frac{\partial \Gamma_s}{\partial H}\right) d\mu_s,
\end{equation}
where $\Delta\Pi(C_z) = \Pi(C_z) - \Pi(0)$, {and the limits are the concentrations of zwitterions in the reservoir along the series}. The second term appears since the concentration of salt in the reservoir, rather than its chemical potential, was fixed in this series. The left-hand side is obtained directly from the disjoining pressure. For the right-hand side, the pore with $H$~=~4 and 5~nm was simulated at the same chemical potentials as the pore with $H$~=~3~nm, and the derivatives at $H$~=~3~nm were calculated by a one-sided finite difference through the three widths ({Sec.~S4}). The error of the right-hand side also includes the systematic error of this finite difference. We compare the integrals rather than the derivatives, because the derivative of $\Pi$ with respect to $\mu_z$ obtained from neighbouring concentrations has an error of the order of its own value, and a smooth fit of $\Pi$ would make it depend on the fitting function. In the integral form, only $\Gamma$ is differentiated, and it is known much more accurately.

\subsection*{Simulated systems}

\begin{table*}[t]
\caption{Simulated systems. All simulations were performed at $T$~=~298~K and the salt concentration in the reservoir $C$~=~0.01~M. The concentration $C_z$~=~0.85~M was simulated only for GlyGly. In the last series, the pore with $H$~=~4 and 5~nm was simulated at the same chemical potentials as the pore with $H$~=~3~nm.\label{tab:runs}}
\setlength{\tabcolsep}{6pt}
\footnotesize
\resizebox{\linewidth}{!}{%
\begin{tabular}{llll}
\hline\hline
series & varied & fixed & zwitterions \\
\hline
concentration of zwitterions & $C_z$~=~0, 0.1, 0.3, 0.5, 0.7, 0.85, 1.0~M & $H$~=~3~nm, $\sigma$~=~$-20$~$\mu$C/cm$^2$ & Gly, GlyGly, $q$~=~0 \\
surface charge density & $\sigma$~=~0, $-5$, $-10$, $-15$, $-20$~$\mu$C/cm$^2$ & $H$~=~3~nm, $C_z$~=~0.1~M & Gly, GlyGly \\
pore width & $H$~=~3, 4, 5, 7, 9, 11~nm & $\sigma$~=~$-20$~$\mu$C/cm$^2$, $C_z$~=~0.1~M & Gly, GlyGly \\
Maxwell relation & $H$~=~4, 5~nm at all $C_z$ & $\sigma$~=~$-20$~$\mu$C/cm$^2$ & Gly, GlyGly, $q$~=~0 \\
\hline\hline
\end{tabular}}
\end{table*}

The simulated systems are listed in Table~\ref{tab:runs}. In all simulations, the target salt concentration in the reservoir is $C$~=~0.01~M. {Since the reservoir is electrically neutral, the concentrations of cations and anions in it are both equal to $C$. At $\sigma \neq 0$, the pore contains practically no anions, and the charge of the walls is compensated by the counterions.} Three series vary one parameter at a time, the concentration of zwitterions $C_z$, the surface charge density $\sigma$ and the pore width $H$. The fourth series gives the derivative $\partial \Gamma_z / \partial H$ for the Maxwell relation. For each set of chemical potentials, a separate simulation of the reservoir gives $P_b$ and the actual concentrations. A simulation of the pore took from $3 \times 10^6$ to $4.6 \times 10^7$ Monte Carlo steps, including independent replicas. The full list of state points is given in {Sec.~S5}.

%% file: sections/results.tex
\section*{Results and Discussion}

\begin{figure*}[t]
  \centering
  \includegraphics[width=0.95\textwidth]{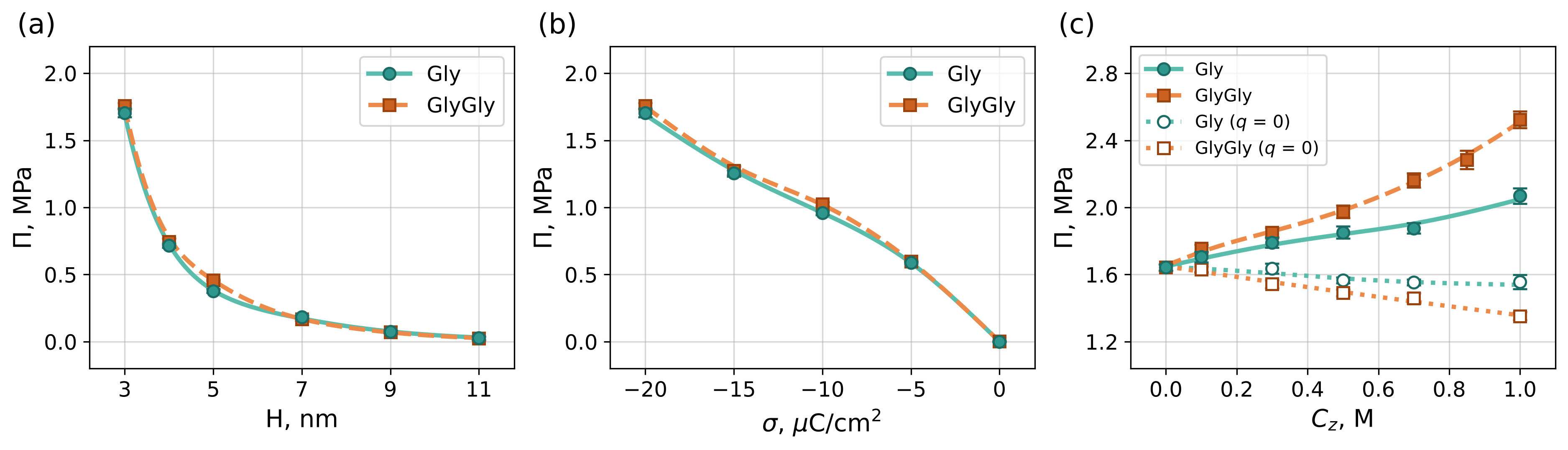}
  \caption{Disjoining pressure $\Pi$ as a function of (a) the pore width $H$, (b) the surface charge density $\sigma$ and (c) the concentration of zwitterions in the reservoir $C_z$ for Gly, GlyGly and, in (c), their uncharged analogues $q$~=~0 (open symbols). Error bars are one standard error, and the lines are smoothing splines. ($C$~=~0.01~M; (a) $\sigma$~=~$-20$~$\mu$C/cm$^2$, $C_z$~=~0.1~M; (b) $H$~=~3~nm, $C_z$~=~0.1~M; (c) $H$~=~3~nm, $\sigma$~=~$-20$~$\mu$C/cm$^2$) \label{fig:pressure}}
\end{figure*}

\subsection*{Zwitterions increase the disjoining pressure}

Figure~\ref{fig:pressure} shows the disjoining pressure. It is positive in all charged pores, so the solution pushes the walls apart. The disjoining pressure decreases rapidly with the pore width, from 1.7~MPa at $H$~=~3~nm to almost zero at $H$~=~11~nm (Fig.~\ref{fig:pressure}a), and both solutes give almost the same values. The pore is filled mainly by counterions, whose number is determined by the charge of the walls. Their osmotic pressure pushes the walls apart, and in a wider pore the same counterions occupy a larger volume, so the pressure decreases~\cite{langmuir1938role, israelachvili2011intermolecular}.

The modified Poisson--Boltzmann theory predicts a qualitatively similar decrease of the disjoining pressure with the pore width (Fig.~12 in Ref.~\cite{vasileva2025osmolyte}). Quantitative differences may arise from the electrical boundary conditions, the representation of the solvent, the distribution of the charges of the walls, and the treatment of the excluded volume and electrostatic correlations. A more direct comparison at the same fixed surface charge is presented in a companion study~\cite{vasileva2026thermomechanicaldft}.

The disjoining pressure increases with the surface charge density, from zero in the uncharged pore to 1.7~MPa at $\sigma$~=~$-20$~$\mu$C/cm$^2$ (Fig.~\ref{fig:pressure}b). Glycine and glycylglycine give almost the same pressure, so at $C_z$~=~0.1~M the counterions set the pressure. At high surface charge, the pressure increases faster. The Poisson--Boltzmann theory for point ions predicts the opposite~\cite{langmuir1938role, netz2001electrostatistics}. In this theory, the additional counterions collect at the walls and the pressure levels off. Real ions have a finite size, and at high charge the layer near the wall is densely packed. The additional counterions therefore go to the middle of the pore, where they collide with each other and push the walls apart~\cite{bikerman1942structure, borukhov1997steric, kilic2007steric}. Electrostatic correlations can counteract this steric contribution and reduce the repulsion between the walls~\cite{moreira2001binding, naji2013perspective}.

The zwitterions increase the disjoining pressure (Fig.~\ref{fig:pressure}c). At $C_z$~=~1.0~M, it reaches 2.1~MPa for glycine and 2.5~MPa for glycylglycine, compared with 1.6~MPa without zwitterions. For glycine, $\Pi$ increases approximately linearly with $C_z$. For glycylglycine, the increase between 0.85 and 1.0~M is steeper than at lower concentrations. This agrees with the sign of the effect predicted by the theory~\cite{vasileva2025osmolyte}. In the theory, the zwitterions also push the walls apart, and glycylglycine has a stronger effect than glycine. For the reason given above, the magnitudes of the effect cannot be compared directly. The uncharged analogues behave in the opposite way, decreasing $\Pi$ by about 5\% and 18\%, respectively, at a nominal reservoir concentration of 1~M. Thus, in this model the increase of the disjoining pressure requires the charges of zwitterions. The models of glycine and glycylglycine differ simultaneously in size and in dipole moment, so their individual effects cannot be separated in these simulations.

\begin{figure*}[t]
  \centering
  \includegraphics[width=0.97\textwidth]{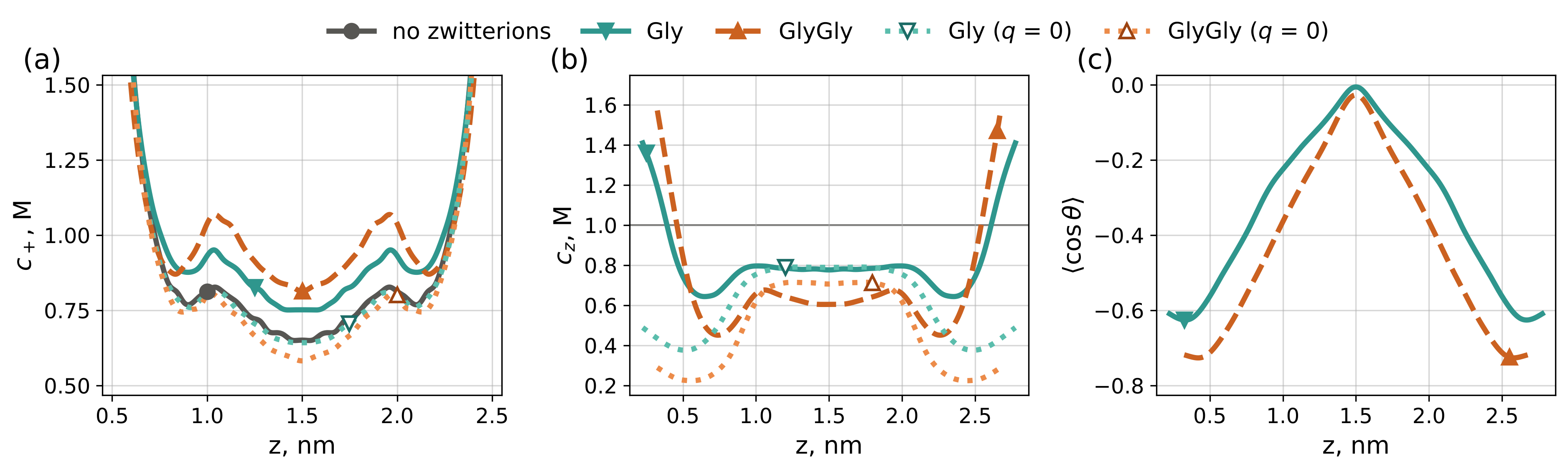}
  \caption{Structure of the pore at $C_z$~=~1.0~M. (a) Concentration of counterions $c_+(z)$ without zwitterions, with Gly, GlyGly and their uncharged analogues $q$~=~0 (open symbols). {The axis is cut at 1.5~M, while at the walls $c_+$ reaches about 10~M.} (b) {Concentration of zwitterions $c_z(z)$. The thin horizontal line is their concentration in the reservoir.} (c) Mean cosine of the angle $\theta$ between the dipole moment of a zwitterion, directed from its negative to its positive charge, and the normal to the nearest wall directed into the pore. The position of a zwitterion is the centre of its hard sphere, the profiles are symmetrized with respect to the midplane, and the lines are smoothing splines. ($C$~=~0.01~M, $H$~=~3~nm, $\sigma$~=~$-20$~$\mu$C/cm$^2$) \label{fig:structure}}
\end{figure*}

\begin{table}[t]
\caption{Contributions to the disjoining pressure $\Pi$ (MPa) in the pore with $H$~=~3~nm and $\sigma$~=~$-20$~$\mu$C/cm$^2$. Each contribution is the difference between the pore and the reservoir, averaged over the central band. The first column gives the values without zwitterions, and the other columns give their changes when $C_z$ increases from 0 to 1~M for the uncharged analogues ($q$~=~0) with the diameters of Gly and GlyGly and for the charged zwitterions. The errors do not exceed 0.05~MPa. The ideal contribution of counterions includes the anions, which are practically absent.\label{tab:contributions}}
\setlength{\tabcolsep}{2.5pt}
\begin{tabular}{l@{}p{10pt}@{}c@{}p{10pt}@{}cc@{}p{10pt}@{}cc}
\hline\hline
 & & & & \multicolumn{5}{c}{change at $C_z$~=~1~M} \\
\cline{5-9}
 & & & & \multicolumn{2}{c}{$q$~=~0} & & \multicolumn{2}{c}{charged} \\
\cline{5-6}\cline{8-9}
contribution & & $C_z$~=~0 & & Gly & GlyGly & & Gly & GlyGly \\
\hline
ideal, counterions & & 2.01    & & $-0.04$ & $-0.11$ & & $+0.23$ & $+0.33$ \\
ideal, zwitterions & & 0       & & $-0.77$ & $-1.11$ & & $-0.59$ & $-0.99$ \\
electrostatic      & & $-1.55$ & & $+0.05$ & $+0.16$ & & $-0.42$ & $-0.52$ \\
hard-sphere        & & 1.18    & & $+0.67$ & $+0.77$ & & $+1.22$ & $+2.06$ \\
\hline
$\Pi$              & & 1.64    & & $-0.09$ & $-0.29$ & & $+0.43$ & $+0.88$ \\
\hline\hline
\end{tabular}
\end{table}

\subsection*{Electrostatic adsorption in a depleted pore}

To find where the zwitterions are located, we consider the structure of the pore at $C_z$~=~1.0~M, where their effect on $\Pi$ is largest (Fig.~\ref{fig:structure}). The counterions form a dense layer at the walls (Fig.~\ref{fig:structure}a). Their concentration in the first layer is close to 10~M, and at 0.7~nm from the wall it is already about 1~M. Anions are practically absent, and the mean concentration of counterions in the pore is more than a hundred times higher than the salt concentration in the reservoir. The zwitterions change this layer only slightly. The charged zwitterions reduce the concentration of counterions in the first layer by 6 to 8\% and push a part of them into the middle of the pore, while the uncharged analogues slightly increase it. Since the number of counterions is fixed by the charge of the walls, these changes amount to a redistribution of the counterions within the pore.

The distribution of zwitterions is more complex (Fig.~\ref{fig:structure}b). {Near the wall, the zwitterions are enriched. Their concentration in the first layer is 1.4~M for glycine and 1.6~M for glycylglycine, while the reservoir contains 1~M.} Behind this layer there is a depleted region, and in the middle of the pore the concentration of zwitterions is also lower than in the reservoir, {about 0.8~M for glycine and 0.6~M for glycylglycine}. As a result, the pore as a whole contains fewer zwitterions than the reservoir. Both effects are stronger for glycylglycine, which has a larger dipole moment and a larger size.

The role of the charges of zwitterions is seen from the comparison with their uncharged analogues. The uncharged molecules are depleted everywhere in the pore, and most strongly at the walls, where the counterions are densest. In the middle of the pore, the uncharged analogues of glycine have the same concentration as glycine, so there the depletion is caused by the excluded volume of the counterions. Near the walls, however, the charged zwitterions are enriched, while the uncharged ones are depleted. Since the two kinds of molecules have the same size, this difference is caused only by the electrostatic interactions. The field of the double layer draws the dipoles towards the wall by the dielectrophoretic force~\cite{budkov2018theory, budkov2020two, vasileva2025osmolyte}, and the negative charges of zwitterions are attracted by the layer of counterions. Such enrichment of zwitterionic molecules at a charged surface caused by the electrostatic interactions is known as electrostatic adsorption~\cite{wang2019electrostatic}. In the middle of the pore, glycylglycine is even slightly more depleted than its uncharged analogue, since there it shares the space with the counterions pushed from the wall.

Near the wall, the zwitterions are strongly oriented with their positive charge towards the wall, and $\langle \cos\theta \rangle$ is negative (Fig.~\ref{fig:structure}c). In the first layer, it reaches $-0.63$ for glycine and $-0.73$ for glycylglycine. The orientation weakens with the distance from the wall and vanishes in the middle of the pore, where the fields of the two walls cancel each other. However, it remains noticeable even at 1~nm from the wall, so in the pore with $H$~=~3~nm most zwitterions are oriented by the field of the walls. Glycylglycine is oriented more strongly than glycine because of its larger dipole moment. This agrees with the dipolar and modified Poisson--Boltzmann theories~\cite{abrashkin2007dipolar, vasileva2025osmolyte}, in which the orientation is also strongest near the wall, decreases towards the middle of the pore together with the field and is stronger for larger dipole moments.

Both the theory and the simulation predict the enrichment of zwitterions at the walls, but they differ in the predicted distribution of zwitterions over the pore. In the theory, the concentration of glycylglycine decreases monotonically towards the middle of the pore, so the pore is enriched with glycylglycine (Fig.~5 in Ref.~\cite{vasileva2025osmolyte}). In the simulation, a depleted layer appears behind the wall layer, and the pore as a whole is depleted at all concentrations of zwitterions. This difference may be caused by the local treatment of the excluded volume, which cannot describe the layering near the wall~\cite{snook1980solvation, kopanichuk2017disjoining}, and by the mean-field approximation for the interaction of zwitterions with ions. A quantitative comparison is further complicated by the differences between the two models in the representation of the solvent, in the distribution of the charges of the walls, in the electrical boundary conditions and in the concentration of zwitterions.

These profiles explain the contributions to the disjoining pressure (Table~\ref{tab:contributions}). Without zwitterions, $\Pi$ is created by the counterions. Their ideal term and the collisions of their hard cores push the walls apart, while the electrostatic attraction between the counterions and the walls pulls them together. The charged zwitterions change all contributions, but the hard-sphere contribution increases most of all, two to three times more than $\Pi$ itself. Most of this increase comes from the collisions of zwitterions with counterions {(Sec.~S3.6)}. The ideal contribution of zwitterions becomes negative, because the pore is depleted of them, and the electrostatic contribution decreases. The ideal contribution of counterions increases slightly, since the zwitterions push a part of the counterions from the wall into the central band (Fig.~\ref{fig:structure}a). For the uncharged analogues, the hard-sphere contribution increases two to three times less, the electrostatic contribution hardly changes, and the pore is depleted more strongly, so $\Pi$ decreases. Part of this difference comes from the reservoir, where the electrostatic part of $P_b$ is negative for the charged zwitterions and close to zero for their uncharged analogues (Table~S6). The decomposition shows how the force is transmitted. It does not show what sets the sign of the effect, since the hard-sphere contribution increases for both kinds of molecules. The Maxwell relation constrains this sign, as shown in the next section.

Thus, the mechanism of the effect differs from the theoretical one. In the theory, the field of the walls draws zwitterions into the pore and increases the dielectric permittivity near the walls, which raises the osmotic pressure in the pore and weakens the screening of the walls~\cite{vasileva2025osmolyte}. In the simulation, the pore contains fewer zwitterions than the reservoir. The electrostatic adsorption draws the zwitterions into the double layer, where they have to share the space with the dense cloud of counterions. Their collisions with the counterions push the walls apart. The uncharged analogues are not drawn into the double layer, and their depletion from the pore prevails, as in the depletion attraction~\cite{asakura1954interaction}. Glycylglycine is drawn into the double layer more strongly than glycine, so its effect is stronger. Both the mean-field theory and the simulations predict electrostatic adsorption of zwitterions near the charged walls, but in the simulation this local enrichment coexists with the depletion of the pore as a whole. The thermodynamic origin of the pressure increase is discussed below.

\begin{figure}[t]
  \centering
  \includegraphics[width=0.5\textwidth]{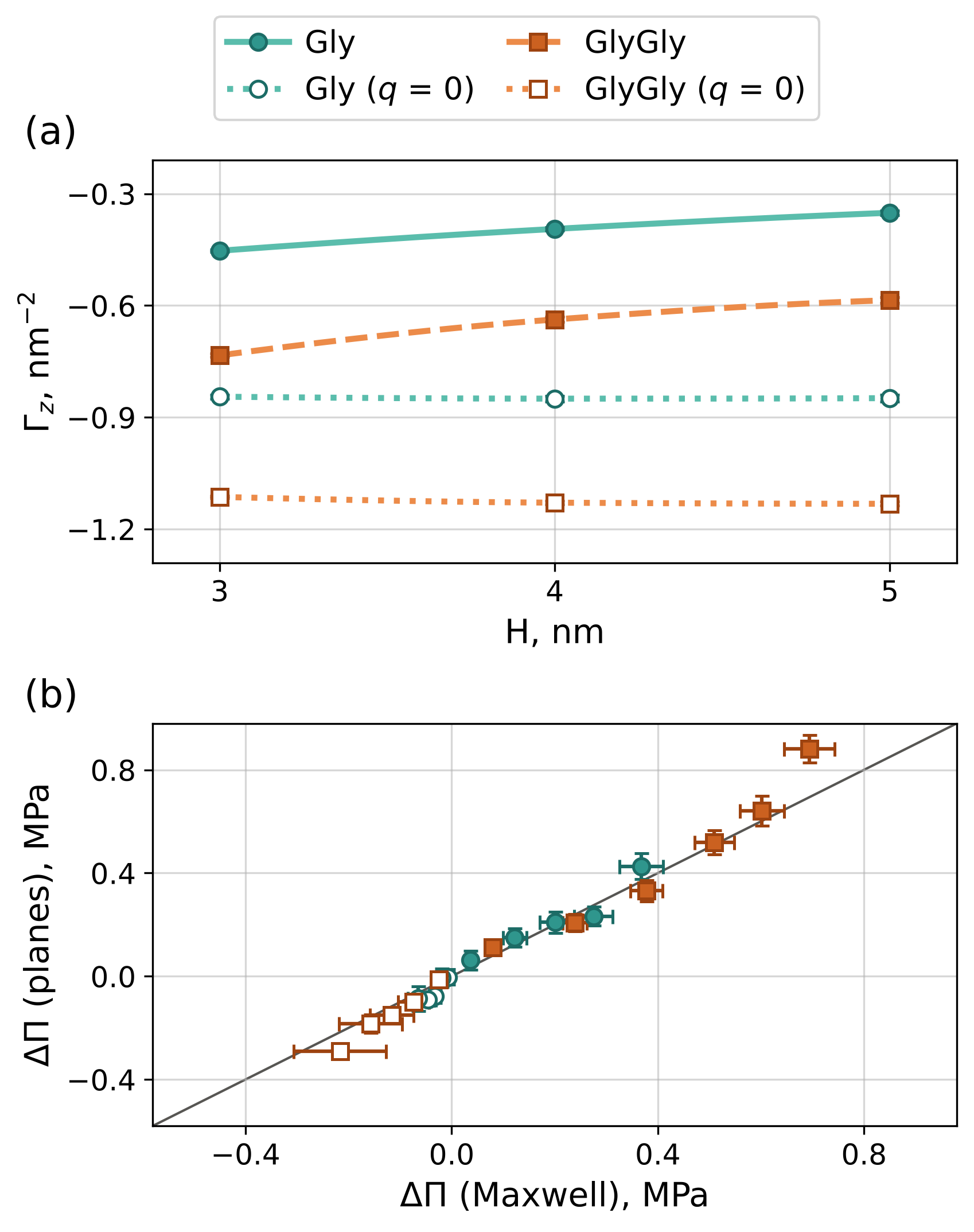}
  \caption{(a) Surface excess of zwitterions $\Gamma_z$ as a function of the pore width $H$ at $C_z$~=~1.0~M for Gly, GlyGly and their uncharged analogues $q$~=~0 (open symbols). (b) Check of the Maxwell relation in the integral form, eq.~\eqref{eq:maxwell_int}, at $H$~=~3~nm. Each point is one concentration of zwitterions in the reservoir. The vertical axis is the change of the disjoining pressure $\Delta\Pi = \Pi(C_z) - \Pi(0)$ calculated by the method of planes, the horizontal axis is the right-hand side of eq.~\eqref{eq:maxwell_int} calculated from the surface excesses, and the line is the diagonal. Error bars are one standard error, in (b) on the horizontal axis together with the systematic error of the derivatives. ($C$~=~0.01~M, $\sigma$~=~$-20$~$\mu$C/cm$^2$) \label{fig:excess}}
\end{figure}

\subsection*{Surface excess and the sign of the effect}

{The results of the previous section seem to contradict each other. The pore as a whole is depleted of zwitterions, and their surface excess $\Gamma_z$ is negative. For such a solute, one could expect that its osmotic pressure in the reservoir pulls the walls together, as in the depletion attraction between colloidal particles in a solution of polymers~\cite{asakura1954interaction}. However, the zwitterions push the walls apart. The Maxwell relation, eq.~\eqref{eq:maxwell}, resolves this contradiction. By this relation, the sign of the effect is set not by $\Gamma_z$ itself but by its dependence on the pore width at a fixed chemical potential of salt and a fixed surface charge density. A negative surface excess can therefore coexist with an increase in the disjoining pressure, provided that the surface excess grows with the pore width.}

{Figure~\ref{fig:excess}a shows the surface excess of zwitterions as a function of the pore width. For both solutes, $\Gamma_z$ is negative, but it increases with $H$. Therefore, $\partial \Gamma_z / \partial H$ is positive, and by eq.~\eqref{eq:maxwell} the disjoining pressure increases with the chemical potential of zwitterions at a fixed chemical potential of salt. The same holds at all concentrations of zwitterions (Table~S7). In the series of Fig.~\ref{fig:pressure}c, the concentration of salt in the reservoir is fixed, so the chemical potential of salt also changes. The integral form of the Maxwell relation below takes this change into account. The uncharged analogues are depleted more strongly, and at $H$~=~3~nm their surface excess is 1.5 to 2 times more negative. It hardly depends on the pore width and even decreases slightly between 3 and 5~nm. For them, $\partial \Gamma_z / \partial H$ is negative, and $\Pi$ decreases.}

The Maxwell relation was also checked quantitatively in the integral form, eq.~\eqref{eq:maxwell_int} (Fig.~\ref{fig:excess}b). If the relation holds, the change of $\Pi$ calculated by the method of planes is equal to the integral of the derivatives of the surface excesses, and the points lie on the diagonal. The two estimates agree within twice the combined uncertainty at all state points except glycylglycine at 1.0~M, where their difference amounts to approximately 0.19~MPa (the upper right point in Fig.~\ref{fig:excess}b). For the uncharged analogues, both sides are negative and agree at all concentrations. The comparison supports the qualitative trends of the pressure response, while its quantitative accuracy is limited by the statistical errors and by the numerical evaluation of the derivatives and integrals of the surface excesses. Thus, the sign of the effect of zwitterions agrees with the dependence of their surface excess on the pore width.

It remains to explain why the surface excess of the charged zwitterions increases with the pore width. The uncharged analogues have the same size, so their surface excess shows the depletion caused by the excluded volume alone. It hardly depends on the pore width (Fig.~\ref{fig:excess}a), since this depletion is caused mainly by the counterions, whose number is fixed by the charge of the walls. The charges raise the surface excess of zwitterions above that of their uncharged analogues, and this gap between the curves in Fig.~\ref{fig:excess}a is the contribution of the electrostatic adsorption. The gap increases with $H$, from about 0.4~nm$^{-2}$ at 3~nm to about 0.5~nm$^{-2}$ at 5~nm. This increase may be related to the overlap of the double layers of the two walls. In a narrow pore, the counterions are compressed, and the field of the walls is screened at a short distance. In a wider pore, the double layer of each wall is more diffuse, and its field draws the dipoles over a broader region. In this picture, the electrostatic adsorption sets the sign of $\partial \Gamma_z / \partial H$, and with it the sign of the effect of zwitterions on $\Pi$. The excluded volume alone would decrease $\Pi$, as it does for the uncharged analogues.

%% file: sections/conclusion.tex
\section*{Conclusions}

Grand canonical Monte Carlo simulations of an electrolyte confined between charged planar walls show that the effect of zwitterionic osmolytes on the disjoining pressure depends on both electrostatic interactions and excluded volume. The zwitterions are represented by the same rigid dipolar hard spheres as in the modified Poisson--Boltzmann theory~\cite{vasileva2025osmolyte}, and the simulations account explicitly for the electrostatic correlations and for the excluded volume of all particles. The normal pressure was obtained by the method of planes and referenced to a bulk reservoir simulated at the same chemical potentials.

At a pore width of 3~nm, a nominal surface charge density of $-20$~$\mu$C/cm$^2$ and a nominal reservoir osmolyte concentration of 1~M, the disjoining pressure increases by approximately 26\% for the glycine model and by approximately 54\% for the glycylglycine model, while the corresponding uncharged hard spheres reduce it by approximately 5\% and 18\%. These results establish the sign of the osmolyte effect within the chosen primitive model. They do not constitute a quantitative prediction for atomistic glycine solutions.

Both charged osmolytes are enriched in the first near-wall layer. When averaged over the full width of the pore, they are depleted. The increase in pressure therefore cannot be ascribed to an excess number of osmolyte molecules in the pore. In the mechanical decomposition, the largest positive change comes from the hard-sphere contribution, predominantly from pairs of osmolytes and counterions. Electrostatic adsorption brings zwitterions into the counterion-rich region and increases this contribution. For the uncharged analogues, depletion leads to a net reduction of the pressure.

The Maxwell relation connects the change in disjoining pressure with the derivative of the osmolyte surface excess with respect to pore width at fixed chemical potentials. The charged osmolytes have a negative surface excess whose derivative is positive over the investigated conditions. The integral form of the relation is consistent with the independently calculated pressures for glycine and for glycylglycine up to 0.85~M. The discrepancy for glycylglycine at 1~M remains unresolved and precludes claiming quantitative agreement throughout the entire concentration range. The relation provides a thermodynamic test complementary to the decomposition of the mechanical pressure.

The simulations are performed at fixed surface charge. Ref.~\cite{vasileva2025osmolyte} treats a fixed surface potential. The model also uses a uniform dielectric constant, rigid osmolytes and walls without dielectric discontinuities, specific adsorption or charge regulation. Consequently, differences between the two approaches cannot be assigned uniquely to electrostatic correlations or excluded volume. In a companion study~\cite{vasileva2026thermomechanicaldft}, we develop a density-functional treatment with nonlocal excluded-volume contributions and ionic correlations, evaluated at the same fixed surface charge. It provides a more direct comparison with the present Monte Carlo data and permits separate tests of the normal pressure, the reservoir equation of state and the concentration profiles.